\documentclass[letterpaper,10pt,conference]{ieeeconf}
\IEEEoverridecommandlockouts
\usepackage{amsmath,amssymb,graphicx,booktabs}
\usepackage{cite,flushend,url}

\newtheorem{theorem}{Theorem}
\newcommand{\R}{\mathbb{R}}
\newcommand{\adj}{\operatorname{adj}}
\newcommand{\norm}[1]{\left\lVert #1\right\rVert}
\newcommand{\T}{^{\mathsf T}}
\newcommand{\AIcredit}{\textsuperscript{\ensuremath{\dagger}}}

\title{FitzHugh--Nagumo Model Identification Using the Output Measurement}
\author{Anna A. Nechaeva and Sergei A. Plotnikov%
\thanks{A. A. Nechaeva is with ITMO University, 49 Kronverksky Pr.,
St. Petersburg 197101, Russian Federation
(e-mail: n3chaeva.annie@yandex.ru).}%
\thanks{S. A. Plotnikov is with the Institute for Problems in Mechanical
Engineering, Russian Academy of Sciences, 61 Bolshoy Ave. V.O.,
St. Petersburg 199178, Russian Federation
(corresponding author, e-mail: waterwalf@gmail.com).}%
\thanks{This work was carried out at IPME RAS with support from the Ministry
of Science and Higher Education of the Russian Federation, project
124041500008-1.}%
\thanks{\AIcredit\, See the acknowledgment for AI attribution and its citation.}}

\begin{document}
\maketitle
\thispagestyle{empty}
\pagestyle{empty}

\begin{abstract}
We consider online identification of two parameters of the
FitzHugh--Nagumo model and an unknown positive output gain from a single
voltage trace. A second-order filter provides a derivative-free
regression with an exponentially decaying initialization residual.
We track this residual through dynamic regressor extension and mixing
(DREM) and use a dynamic matrix gain in the adaptation law. We give
sufficient conditions for noiseless convergence and prove that, under
persistent excitation of the measured determinant, the ultimate
coefficient error is bounded by a constant times the amplitude of
bounded measurement noise. A numerical study compares the dynamic gain with
classical fixed-gain DREM using the same filtered data, both with
and without noise.\AIcredit
\end{abstract}


\section{Introduction}\label{sec1}

Mathematical models and signal analysis are used to study neural dynamics and electrophysiological signatures associated with epilepsy \cite{GER20,GRU26}, schizophrenia \cite{LAN20,SHA25}, autism spectrum disorder \cite{KUR23}, and attention-deficit/hyperactivity disorder \cite{MEA21}. Analysis of electroencephalography (EEG) is complicated by artifacts, noise, nonstationarity, and intersubject variability \cite{KRO09}. NeuroPhysNet, which incorporates a neuron model, improved motor-imagery classification over the baselines evaluated on its EEG dataset \cite{XIA24}. Motor-intent classification also has applications in brain--computer interfaces for assistive robotics \cite{SUL25}.

The Hodgkin--Huxley model \cite{HOD52,HOD52a} describes ionic currents and excitability in the squid giant axon. Its multiple state variables and parameters complicate identification from partial measurements. The FitzHugh--Nagumo (FHN) model \cite{FIT61a,NAG62} is a two-variable phenomenological model that captures qualitative features of excitability using a voltage and a recovery variable. Its two-dimensional structure facilitates phase-plane analysis, bifurcation studies, large-scale network simulations, parameter estimation and hardware implementation \cite{GHA25,SHI25}.

Identifying FHN model parameters is challenging when only the voltage is measured. Output-equation least squares has been studied for voltage-clamp data \cite{CHE12}, and filtered speed-gradient schemes have been applied to FHN networks \cite{RYB23,RYB26}. Adaptive identification has also been studied for neural mass models \cite{PLO24a,PLO24}, including observers with dynamic matrix gains \cite{POS12}. Dynamic regressor extension and mixing (DREM) allows a different excitation condition from standard gradient estimation on the original vector regression \cite{ARA16}.

The goal is to identify two FHN parameters and an unknown measurement gain from one scaled voltage trace. We track the causal filter's initialization residual through DREM, prove convergence and noise bounds for the dynamic-gain law, and compare it with fixed-gain DREM on simulated voltage traces.\AIcredit

\section{Model and Filtered Regression}

Consider the FHN model
\begin{equation}
\begin{aligned}
\dot u &=u-u^3/3-v+I_{\mathrm{ext}},\\
\dot v &=\varepsilon(u-a-bv),& y&=cu .
\end{aligned}
\label{eq:fhn}
\end{equation}
The constants \(\varepsilon\in(0,1)\) and \(I_{\mathrm{ext}}\) are
known, while \(a\in\R\), \(b>0\), and \(c>0\) are unknown. Here \(y\)
is a scaled single-cell model voltage. It is bounded for every
finite initial state. For \(U=(u^2+v^2/\varepsilon)/2\),
\[
 \dot U=u^2-u^4/3+I_{\mathrm{ext}}u-av-bv^2\le C_U-k_U U
\]
for suitable \(C_U,k_U>0\). The measured signal is \(y_m=y+\nu\),
where \(\nu\) is a bounded additive disturbance. If both \(a\) and
the constant current are unknown, shifting \(v\) and \(I_{\mathrm{ext}}\)
by the same constant \(\kappa\) and replacing \(a\) by \(a-b\kappa\)
leaves the measured trace unchanged for a free initial recovery
state.

Differentiating the first equation of \eqref{eq:fhn} and
eliminating \(v\) gives
\begin{equation}
\ddot y=\theta_1\dot y+\theta_2\tfrac{d}{dt}(y^3)
+\theta_3y+\theta_4y^3+\theta_5 ,
\label{eq:io}
\end{equation}
where the entries of the constant vector \(\theta\) are
\begin{equation}
\begin{aligned}
\theta_1&=1-\varepsilon b,&\theta_2&=-1/(3c^2),\\
\theta_3&=\varepsilon(b-1),&\theta_4&=\varepsilon b\theta_2,\\
\theta_5&=c\varepsilon(a+bI_{\mathrm{ext}}).
\end{aligned}
\label{eq:theta}
\end{equation}
The physical parameters follow from
\begin{equation}
 b=\frac{1-\theta_1}{\varepsilon},\qquad
 c=\sqrt{-\frac{1}{3\theta_2}},\qquad
 a=\frac{\theta_5}{c\varepsilon}-b I_{\mathrm{ext}} .
\label{eq:inverse}
\end{equation}
When evaluating \eqref{eq:inverse} on the estimates, the positive
real square root is defined whenever \(\hat\theta_2<0\).

\subsection{Second-Order Filtering}

Use the second-order filter
\begin{equation}
 W(p)=\frac{1}{(\tau_1p+1)(\tau_2p+1)},\qquad
 \tau_1,\tau_2>0,
\label{eq:filter}
\end{equation}
where \(p\) denotes the differentiation operator in transfer-function
notation. All filter states start at zero. For an input trace \(w\),
define
\begin{equation}
\begin{aligned}
x[w]&=p^2 W(p)w,\\
z[w]&=\big(pW(p)w,\ pW(p)w^3,\ W(p)w,\ W(p)w^3,\ 1\big)\T .
\end{aligned}
\label{eq:signals}
\end{equation}
The three transfer functions \(W,pW,p^2W\) are proper and stable,
so the realization requires only measurements of \(w\).
The channel \(p^2W\) has feedthrough \(1/(\tau_1\tau_2)\).

\subsection{Initialization Residual}

Set \(x=x[y]\) and \(z=z[y]\). Let \(h(t)\) and \(S(t)\) denote
the impulse and unit-step responses of \(W\). Applying the
unilateral Laplace transform to \eqref{eq:io} yields
\begin{equation}
\begin{aligned}
 x(t)&=z(t)\T\theta+r_f(t),\\
 r_f(t)&=y(0)\dot h(t)+\theta_5\big(S(t)-1\big)\\
 &\quad+\big[\dot y(0)-\theta_1 y(0)-\theta_2 y^3(0)\big]h(t).
\end{aligned}
\label{eq:rf}
\end{equation}
The term \(S-1\) accounts for retaining the unit component
in \eqref{eq:signals}. When \(\tau_1=\tau_2=\tau\),
\(h(t)=te^{-t/\tau}/\tau^2\) and
\(S(t)=1-(1+t/\tau)e^{-t/\tau}\).
Consequently, for any \(0<\alpha_f<\lambda_f\), with
\(\lambda_f=\min\{1/\tau_1,1/\tau_2\}\), there is a constant \(C_f\)
such that \(|r_f(t)|\le C_f e^{-\alpha_f t}\).
The estimator uses \eqref{eq:signals} directly, and the residual
in \eqref{eq:rf} is used in the analysis.\AIcredit

\section{Dynamic Regressor Mixing and Adaptation}

For \(\ell>0\), use the Kreisselmeier extension \cite{ARA23}
with \(Z\in\R^{5\times5}\) and \(X\in\R^5\):
\begin{equation}
\begin{aligned}
 \dot Z&=-\ell Z+zz\T, & Z(0)&=0,\\
 \dot X&=-\ell X+zx, & X(0)&=0 .
\end{aligned}
\label{eq:extension}
\end{equation}
Let \(\Delta=\det Z\) and \(Y=\adj(Z)X\). Vector norms below are
Euclidean, and matrix norms are the corresponding induced norms.
Since \(Z\) is positive semidefinite, \(\Delta\ge0\). Subtracting
the two equations in \eqref{eq:extension} after multiplying the
first by \(\theta\) yields
\begin{equation}
\begin{aligned}
 X-Z\theta &=\int_0^t e^{-\ell(t-s)}z(s)r_f(s)\,ds,\\
 Y&=\Delta\theta+w_0,\qquad
 w_0=\adj(Z)(X-Z\theta).
\end{aligned}
\label{eq:mixing}
\end{equation}
The boundedness of \(z\) implies boundedness of \(Z\) and its
adjugate, and the stable convolution gives
\(\norm{w_0(t)}\le K_0e^{-\beta t}\)
for any \(0<\beta<\min\{\ell,\lambda_f\}\) and some \(K_0>0\).

The adaptive law and its gain update are
\begin{equation}
\begin{aligned}
 \dot{\hat\theta}&=P\Delta(Y-\Delta\hat\theta),\\
 \dot P&=dP-d\Delta^2P^2,\qquad P(0)=P(0)\T\succ0,\quad d>0.
\end{aligned}
\label{eq:law}
\end{equation}
Classical gradient DREM \cite{ARA16} uses the parameter update in
\eqref{eq:law} with a constant positive diagonal gain. The comparison below uses one
common scalar gain for all five channels.

\subsection{Noiseless Convergence}

\begin{theorem}
Assume that \(\nu=0\),
\(\int_0^\infty\Delta^2(s)\,ds=\infty\), and
\(0<d<2\min\{\ell,\lambda_f\}\).
Then the estimator \eqref{eq:law} satisfies
\(\hat\theta(t)\to\theta\) for any initial estimate.
\label{thm:clean}
\end{theorem}

\begin{proof}
The inverse gain \(Q=P^{-1}\) satisfies
\begin{equation}
 Q(t)=e^{-dt}Q(0)+d\int_0^t e^{-d(t-s)}\Delta^2(s)\,ds\,I .
\label{eq:gain}
\end{equation}
Inverting this positive definite solution at each finite time gives
\(p_* I\preceq P(t)\preceq e^{dt}P(0)\), where
\(p_*^{-1}=\max\{\lambda_{\max}(Q(0)),\|\Delta\|_\infty^2\}\).
For \(e=\hat\theta-\theta\), \eqref{eq:law} gives
\(\dot e=-P\Delta^2 e+P\Delta w_0\).
By Young's inequality in the inner product induced by \(P\),
\(V=\norm{e}^2/2\) satisfies
\[
 \dot V\le-p_*\Delta^2 V+\tfrac12\lambda_{\max}(P)\norm{w_0}^2 .
\]
Choose \(d/2<\beta<\min\{\ell,\lambda_f\}\).
The last term is bounded by \(K e^{-(2\beta-d)t}\) for some
\(K>0\). Integrating the inequality gives
\[
\begin{aligned}
 V(t)\le{}&e^{-p_*\int_0^t\Delta^2(\xi)\,d\xi}V(0)\\
 &+K\int_0^t e^{-p_*\int_s^t\Delta^2(\xi)\,d\xi}
                   e^{-(2\beta-d)s}\,ds.
\end{aligned}
\]
The assumed divergence makes both homogeneous factors tend to
zero for each fixed lower limit of integration. Dominated
convergence applies to the integral because its integrand is
bounded by \(e^{-(2\beta-d)s}\).
\end{proof}

\begin{figure*}[t]
\centering
\includegraphics[width=\textwidth]{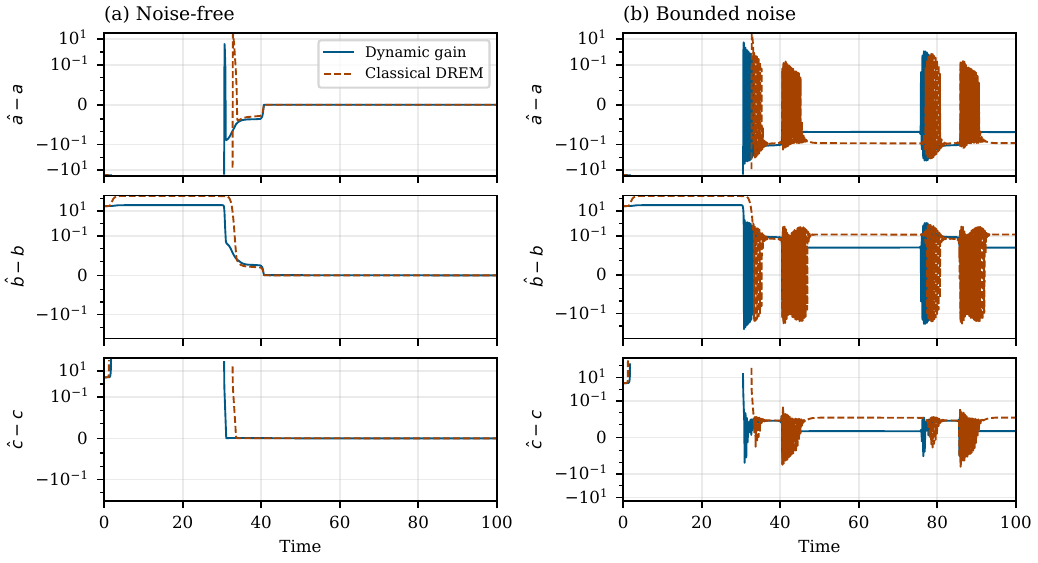}
\caption{Physical-parameter estimation errors with the original filter.
The rows show the errors in \(a\), \(b\), and \(c\), respectively.
Each vertical axis uses a symmetric log scale with a linear
region for magnitudes up to \(10^{-3}\). Gaps in the curves for
\(a\) and \(c\) mark intervals with \(\hat\theta_2\ge0\), where
the real-valued recovery in \eqref{eq:inverse} is undefined.}
\label{fig:physical}
\end{figure*}

\subsection{Bounded Measurement Noise}

\begin{theorem}
Fix an amplitude limit \(\|\nu\|_\infty\le\eta_0\). Let
\(\Delta_m\) denote the determinant obtained when
\eqref{eq:signals} and \eqref{eq:extension} are driven by
\(y_m\). Assume persistent excitation of the measured determinant,
\begin{equation}
 \int_t^{t+L}\Delta_m^2(s)\,ds\ge\mu,\qquad t\ge0,
 \quad L,\mu>0 .
\label{eq:pe}
\end{equation}
Then for any \(d>0\),
\(\limsup_{t\to\infty}\norm{\hat\theta(t)-\theta}
 \le C\|\nu\|_\infty\),
where \(C\) is independent of the particular disturbance
for fixed \(\eta_0,L,\mu\).
\label{thm:noise}
\end{theorem}

\begin{proof}
Write \(\eta=\|\nu\|_\infty\). On the bounded range of
\(y_m\), the map \(w\mapsto w^3\) is Lipschitz. Properness and
stability of the filters in \eqref{eq:signals} imply that
\(\|x[y_m]-x[y]\|_\infty+\|z[y_m]-z[y]\|_\infty\le C_1\eta\)
for some \(C_1>0\). Thus the measured regression residual is
\(r_f+r_\nu\), with \(\|r_\nu\|_\infty\le C_2\eta\).
The same convolution as in \eqref{eq:mixing}, using the
measured regressor, and boundedness of \(\adj(Z_m)\) give
\(Y_m=\Delta_m\theta+w_m\), where
\(\norm{w_m(t)}\le C_3e^{-\beta t}+C_4\eta\).

For the measured inverse gain \(Q_m\), \eqref{eq:gain}
and \eqref{eq:pe} give
\[
 Q_m(t)\succeq e^{-dL}\min\{\lambda_{\min}(Q_m(0)),d\mu\}I .
\]
Use the initial contribution for \(t\le L\) and the most
recent \(L\)-window thereafter. Hence the measured gain
\(P_m\) is uniformly bounded above and below by positive
multiples of \(I\). If \(P_m\succeq\underline p I\), the transition
matrix of \(\dot e=-P_m\Delta_m^2 e\) satisfies
\[
 \norm{\Phi(t,s)}\le e^{\underline p\mu}
                    e^{-\underline p\mu(t-s)/L},\qquad t\ge s,
\]
by counting complete windows in \([s,t]\).
Variation of constants for the forcing \(P_m\Delta_m w_m\)
gives the ultimate bound. In particular, when \(\eta=0\),
\eqref{eq:pe} yields convergence for every \(d>0\). For sufficiently
small \(\eta\), the estimate eventually enters a neighborhood of
\(\theta\) where \(\hat\theta_2<0\) and \eqref{eq:inverse} is locally
Lipschitz. The same order of ultimate bound then holds for the
physical parameters.
\end{proof}

\subsection{Excitation from Periodic Voltage}

A noiseless voltage that tends to a nonconstant smooth periodic
trace satisfies \eqref{eq:pe} with \(\Delta_m=\Delta\).
Indeed, the stable filters in \eqref{eq:signals} give
\(z(t)-z_{\rm per}(t)\to0\), where \(z_{\rm per}\) is the
periodic steady-state regressor. Let \(T\) be its voltage
period. If \(r^\mathsf{T}z_{\rm per}\) vanishes over one
period, the absence of zeros of \(W(\mathrm{i}2\pi k/T)\)
for integer \(k\) implies
\[
  (r_1+3r_2 y_{\rm per}^2)\dot y_{\rm per}
     +r_3 y_{\rm per}+r_4 y_{\rm per}^3+r_5=0 .
\]
Here the constant channel is preserved because \(W(0)=1\).
Every regular level in the interior of the voltage range is
crossed with both signs of \(\dot y_{\rm per}\). Subtracting
the two evaluations at each such level gives \(r_1=r_2=0\),
since the regular levels are dense. The remaining polynomial
vanishes on the voltage range, so \(r_3=r_4=r_5=0\).
Thus the period Gramian of \(z_{\rm per}\) is positive
definite. Using the last period in \eqref{eq:extension} gives
a uniform positive lower bound on \(\Delta(t)\) for all
sufficiently large \(t\). This implies \eqref{eq:pe}, with a
longer window to include the startup interval. Under small
bounded noise, \(z_m-z=O(\eta)\) uniformly, so
\(Z_m-Z=O(\eta)\) by \eqref{eq:extension}. The determinant is
Lipschitz on the bounded matrix set, and the eventual positive
lower bound persists for sufficiently small \(\eta\).
For a constant noiseless voltage the steady-state regressor
is constant, \(Z(t)\) tends to a rank-one matrix, and this
excitation argument does not apply.\AIcredit

\section{Numerical Comparison}

\begin{figure}[t]
\centering
\includegraphics[width=\columnwidth]{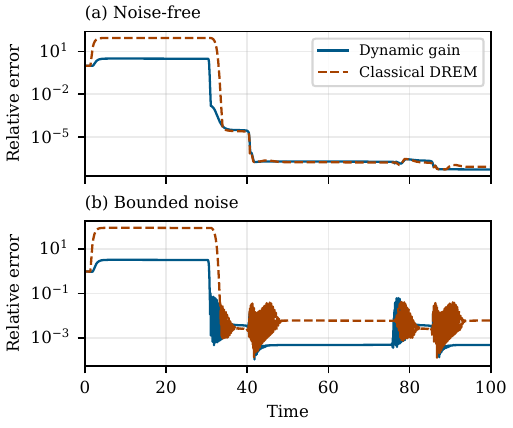}
\caption{Relative coefficient error
\(\norm{\hat\theta(t)-\theta}/\norm{\hat\theta(0)-\theta}\).}
\label{fig:coeff}
\end{figure}

\begin{figure*}[t]
\centering
\includegraphics[width=\textwidth]{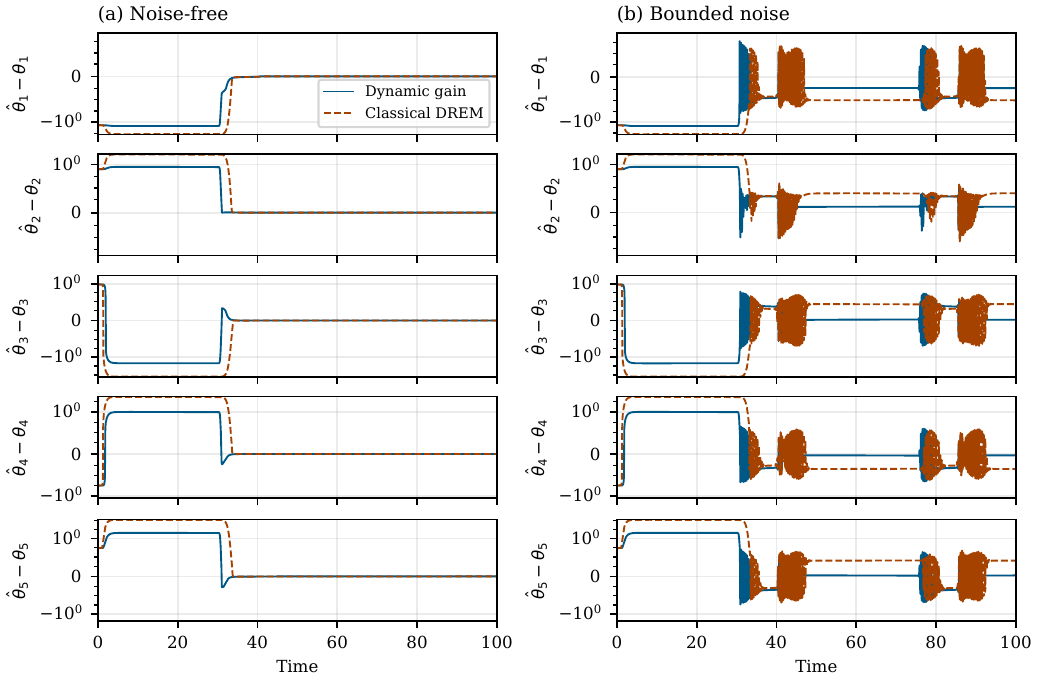}
\caption{Estimation errors in the five regression coefficients.
Each vertical axis uses a symmetric log scale with a linear
region for magnitudes up to \(10^{-3}\).}
\label{fig:components}
\end{figure*}

The simulated FHN system has \(a=0.7\), \(b=0.1\), \(c=0.9\),
\(\varepsilon=0.08\), \(I_{\mathrm{ext}}=1\), and
\((u(0),v(0))=(0.7,0.4)\).
Both estimators use \(\tau_1=\tau_2=0.02\), \(\ell=0.4\), and
\(\hat\theta(0)=(-0.9,-0.02,0.8,-0.1,0.15)\T\).
The dynamic law uses \(d=0.45\) and \(P(0)=2I\). We integrate
the differential equations as written, without saturation or gain
projection. The plant and filter states are integrated with an
adaptive Runge--Kutta method. For the extension and adaptation,
we use a uniform step of \(10^{-3}\) and hold each forcing term
at the average of its endpoint samples over a step.

The scalar gain \(\gamma\) for classical DREM is obtained by
matching the homogeneous error contraction of the two laws,
computed along the same noise-free determinant, at \(t=40\).
For \(P(t)=q(t)^{-1}I\), this means
\[
 \gamma=\frac{\int_0^{40}\Delta^2(s)q(s)^{-1}\,ds}
               {\int_0^{40}\Delta^2(s)\,ds}.
\]
This calibration matches the initial-error multiplier in the
absence of forcing in the error equation. The startup residual
still acts on both estimators. The gain is held fixed in the noisy
run, which uses
\(\nu(t)=10^{-3}\big(0.6\sin(17t)+0.4\sin(91t)\big)\).

The calibrated gain is \(\gamma=180.08\).
Figure~\ref{fig:coeff} reports the relative coefficient error.
The filter startup transient causes a visible increase for both laws. For both estimators the error is below \(3\times10^{-7}\) at
\(t=50\) in the noiseless run. In the noisy run, at \(t=100\)
the error is \(4.85\times10^{-4}\) for the dynamic gain and
\(6.10\times10^{-3}\) for classical DREM.

Figure~\ref{fig:components} shows the error in each regression
coefficient. Figure~\ref{fig:physical} shows the physical-parameter errors, and
Table~\ref{tab:rmse} reports the corresponding root-mean-square
errors (RMSEs) on \(60\le t\le100\) for the noisy run. In
this comparison, the dynamic gain reduces the RMSEs in \(b\)
and \(c\), while classical DREM has the smaller RMSE in \(a\).
The physical recovery of \(b\) divides coefficient errors by
\(\varepsilon\), and the estimate of \(a\) combines the errors in
\(\hat b,\hat c,\hat\theta_5\). The smaller coefficient-vector
error therefore need not yield a smaller error for each
physical parameter. Repeating calibration and simulation at half the time step changed each noisy RMSE by less than 0.02\%.\AIcredit

\begin{table}[t]
\centering
\caption{Physical-Parameter RMSE on \(60\le t\le100\) with Noise}
\label{tab:rmse}
\begin{tabular}{@{}lrrr@{}}
\toprule
Estimator & \(a\) & \(b\) & \(c\) \\
\midrule
Dynamic gain   & 0.1987 & 0.1248 & 0.00143 \\
Classical DREM & 0.1592 & 0.1577 & 0.00343 \\
\bottomrule
\end{tabular}
\end{table}

\section{Conclusion}

The second-order filter and DREM yield a regression with a
decaying startup residual for a single scaled FHN output.
Accounting for this residual gives a sufficient noiseless
convergence condition for the dynamic-gain law. A separate
persistent-excitation condition gives an ultimate error bound
for bounded measurement noise. The numerical example shows how the gain choice affects errors in the recovered parameters.\AIcredit

\section*{Acknowledgment}

ChatGPT (OpenAI) \cite{CHATGPT} assisted with drafting and analysis
(marked \AIcredit), simulation code, and figures.

\bibliographystyle{IEEEtran}
\bibliography{FHN_IEEE_LCSS}

\end{document}